# Boosting-Based Device Selection for Synthesizing the Hardware Architecture of Automated Process Control Systems

***R. M. Zakirzyanov***[1]

[1]*NEXT engineering, Sibgat Khakim str, 62, Kazan, Russia, zr@nexteng.ru*

***Abstract**. Automated process control systems (APCS) have a hierarchical tree-like hardware architecture and are built from off-the-shelf components of a distributed control system. Their structural optimization is a constrained combinatorial problem in which the choice of the next device type at each construction step largely determines the quality of the obtained solution. A learning-augmented approach is proposed: a gradient boosting model is trained on intermediate states extracted from elite solutions of a previously developed hybrid synthesis algorithm and then guides device selection during the construction of the hierarchical structure. The model is integrated softly, supplying selection probabilities that replace the pheromone component of the ant colony optimization rule. A computational experiment on instances of 100 to 800 signals compares random selection, the baseline ant colony optimization and the boosting-guided variant by feasibility, solution cost and its variability. On large-scale instances the boosting-guided variant yields significantly lower mean cost and far more stable solutions, with the advantage growing with problem size.*

## I. Introduction

The design of the hierarchical hardware architecture of an APCS is performed mainly manually, and for large objects with more than a thousand input/output signals the number of admissible variants grows exponentially with the number of I/Os [1, 2]. To automate the design, metaheuristic algorithms are applied [3], among which the ant colony optimization (ACO) [4] has been used for structural optimization tasks [5] and has shown stable results for the considered problem [1, 6]. The efficiency of such algorithms depends substantially on the constructive step, namely the selection of the next device type when the structure is built. This step is the most complex element of the tree construction, since the admissible set of device types changes with the hierarchy level, the number of free interfaces and the remaining signals. Existing rules (random selection, static heuristics and the probabilistic rule of ACO [4]) do not use the experience accumulated in earlier solutions. Following the direction of learning-augmented optimization [7], the present work employs a trainable gradient boosting model as an expert mechanism of device selection, aiming to increase the probability of obtaining feasible solutions and to reduce the variability and the mean cost of the obtained solutions.

## II. Materials and Methods

The synthesis of the hardware architecture is treated as a constrained combinatorial optimization problem. The sets of signals $A$, signal types $B$, communication interfaces $F$ and device types $U$ are introduced. The structure is a tree whose leaves attach the signals and whose internal nodes are relays and processors selected from $U$. The objective is the minimization of the total cost of the structure:

$$C = \sum_i C_i x_i \rightarrow min, \tag{1}$$

where $C_i$ is the cost of device $i$ and $x_i$ indicates its inclusion in the structure. The solution must satisfy the constraints on memory, signal processing time, failure probability, number of interfaces, number of hierarchy levels and signal placement [8]. The construction proceeds from the leaves to the root. At step $k$, in the state $s_k$, one device type is chosen from the admissible set:

$$u_k \in U_{available}(s_k). \tag{2}$$

The quality of the whole solution depends on this choice, which motivates its trainable implementation. The training data are the intermediate states extracted from the solutions of the

Author’s version of the contribution published in the Book of Abstracts of the 10th International Conference on Information, Control, and Communication Technologies (ICCT-2026), Astrakhan, Russia, September 28 – October 3, 2026. Published version available at: https://disk.360.yandex.ru/d/Tz34lmMk0HmMuw

hybrid synthesis algorithm [1, 6]. For each construction step a feature vector $X = (x_1, ..., x_n)$ is formed from the current state of the tree: the hierarchy level, the number of unassigned signals and their split into different types, the number of free communication interfaces, the average signal cost, the memory occupancy of the current device and the margins to the signal processing time and failure probability limits. The target label is the device type chosen at the given step in the elite solutions, that is the feasible solutions of the lowest cost, $y = u*$. Thus, the formation of the training sample reduces to a multiclass classification problem whose classes are the device types of the set $U$.

For the considered problem a gradient boosting model is preferable to a neural network: the training sample is moderate in size, the model must be interpretable for the engineer, and the inference must be fast, since the model is queried at every construction step. The XGBoost implementation [9] is used. The alternatives LightGBM and CatBoost possess similar properties. The model maps the state vector to the type of the recommended device, $f(X) \rightarrow u$, and returns a ranking of the admissible device types.

The model is integrated into the tree construction procedure as follows: at each step the feature vector is computed from the state of the tree, the model returns the device ranking, and a device is selected. The integration is soft: the model does not replace the metaheuristic but supplies the selection probabilities $P(u_i|X)$, which are substituted for the pheromone component of the ACO rule:

$$P_i = \frac{p_i^{\alpha} h_i^{\beta}}{\sum_j p_j^{\alpha} h_j^{\beta}}, \tag{3}$$

where $p_i$ is the model prediction for device $i$, $h_i$ is the heuristic value, and $\alpha$ and $\beta$ are the weighting parameters, preserving the stochastic nature of the search.

## III. Computational experiment

The computational experiment compares three constructive rules on instances of 100 to 800 I/O signals: random selection (Random), the baseline ant colony optimization (ACO) and the boosting-guided variant (ML-ACO). ACO and ML-ACO use the same selection weights, differing only in the source of the selection signal. The mean solution cost versus the number of signals is shown in Fig. 1, the convergence on a 400-signal instance is shown in Fig. 2, and detailed metrics for that instance are shown in Table 1. On small instances the broader stochastic search of ACO finds lower-cost solutions, whereas on large instances (400 signals and more) ML-ACO yields a significantly lower mean cost: up to 46% at 800 signals (Wilcoxon $p < 0.001$) and a markedly lower coefficient of variation. ACO can still reach a lower single-run cost (Table 1), whereas ML-ACO wins on the mean cost and stability, the advantage growing with problem size.

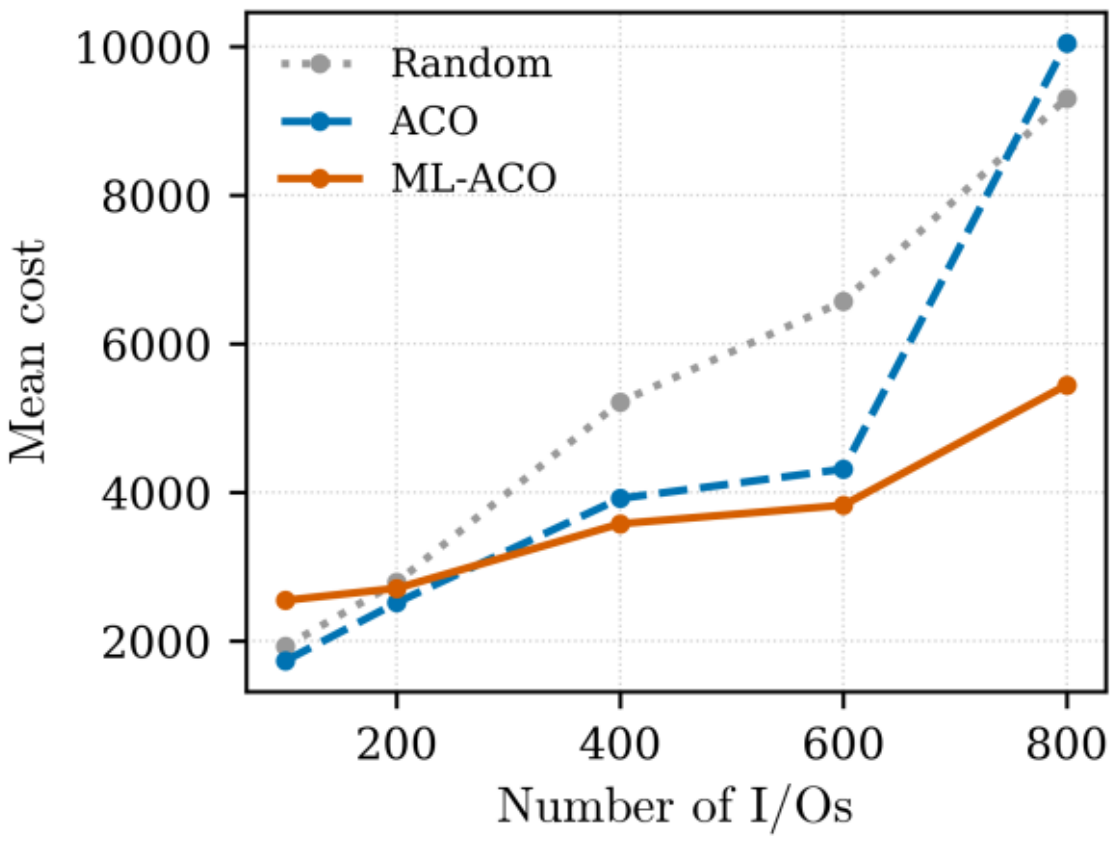

Fig.1. Mean cost versus the number of I/Os

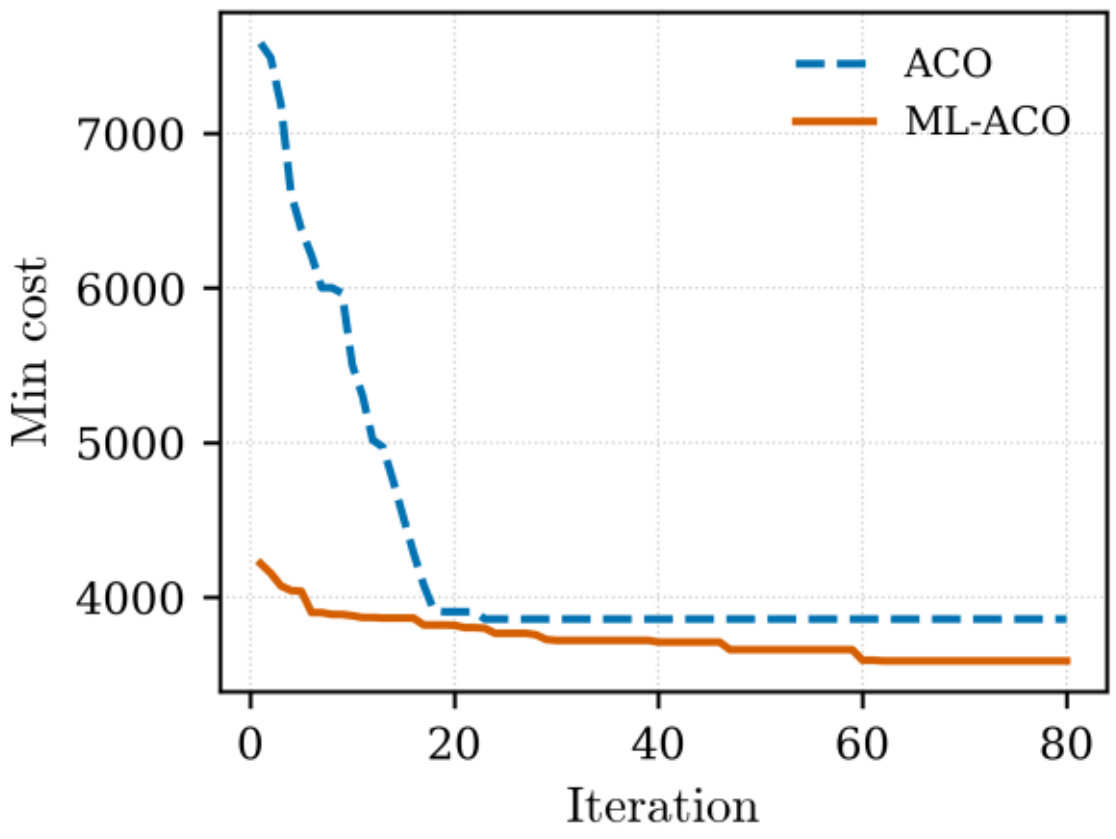

Fig.2. Convergence of the best cost over iterations (400

I/Os)

ACO and ML-ACO remain feasible on all instances, while random selection degrades on the largest ones. The price of the learned guidance is a higher construction time, since the model is queried at every step.

Table 1. Comparison of the constructive rules (400 I/Os)

| *Method* | *W, %* | Min cost | Mean cost | *CV* | *Time, s* |
| --- | --- | --- | --- | --- | --- |
| Random | 100 | 4211 | 5214 | 0.098 | 1.0 |
| ACO | 100 | 2958 | 3917 | 0.137 | 24.0 |
| ML-ACO | 100 | 3313 | 3575 | 0.039 | 401.8 |

## IV. Conclusion

A method for forming a training sample from the solutions of the synthesis algorithm has been proposed, a gradient boosting model for the selection of device types has been built, and its soft integration into the tree construction through the substitution of selection probabilities for the pheromone has been developed. The experiment shows that the boosting-guided selection produces more stable and, on large-scale instances, lower-cost architectures than the baseline, the advantage growing with problem size, at the cost of a higher construction time. The combination follows the learning-augmented optimization paradigm: the metaheuristic generates experience and the boosting model reuses it to guide new constructions. Effective use of gradient boosting requires a feature selection and the determination of the optimal number of trees: both reduce the inference cost that dominates the construction time and improve the quality of selection. Further development also includes the verification of the obtained architectures on industrial objects of continuous productions.